\documentclass[11pt,a4paper]{article}

\usepackage[T1]{fontenc}
\usepackage[utf8]{inputenc} 
\usepackage{graphicx}
\usepackage{amsmath,amssymb}
\usepackage{cite}
\usepackage[colorlinks=true,linkcolor=blue,citecolor=blue,urlcolor=blue,
  pdftitle={Analytic structure of the unpolarised small-x color dipole gluon TMD from the dilogarithmic dipole S-matrix},
  pdfauthor={Mariyah Siddiqah, Nahid Vasim, Mushood Nabi}]{hyperref}
\usepackage{QCDEX2026}

\begin{document}

\noindent\includegraphics[width=0.4\textwidth]{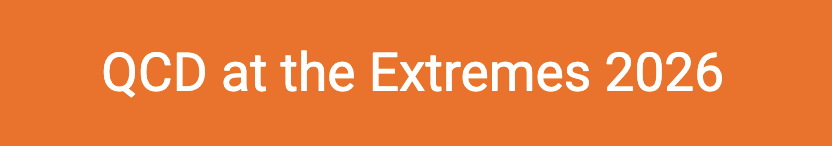}\par
\vspace{0.6em}
\begin{center}
  {\LARGE\bfseries\boldmath Analytic structure of the unpolarised small-$x$\\ color dipole gluon TMD from the dilogarithmic\\ dipole $S$-matrix\par}
  \vspace{0.8em}
  {\large
    Mariyah Siddiqah$^{1}$,
    Nahid Vasim$^{2}$
    \quad and\quad Mushood Nabi$^{3,*}$\par}
  \vspace{0.5em}
  {\small
    $^{1}$Department of Physics, University of Kashmir, Kupwara Campus, India\par
    $^{2}$Indian Institute of Technology Delhi, New Delhi, India\par
    $^{3}$Department of Physics, University of Kashmir, Srinagar\par}
  \vspace{0.35em}
  {\small $^{*}$Corresponding author: \href{mailto:mushhoodnabi@gmail.com}{mushhoodnabi@gmail.com}\par}
  \vspace{0.35em}
  {\small\itshape refereed by the conveners of QCDEX2026\par}
\end{center}
\vspace{0.5em}

\begin{abstract}
We revisit the unpolarised color-dipole gluon distribution obtained from the analytic dilogarithmic dipole $S$-matrix. That $S$-matrix comes from the Balitsky--Kovchegov equation with its quadratic term in $S$ dropped, an approximation that is under control in the saturation region, $S\ll1$, but not in the dilute region $k_\perp\gg Q_s$. For the distribution as a function of $q=k_\perp/Q_s$ we derive the two endpoint behaviours: $G(q)=M_0q^2+o(q^2)$ near the origin, and $G(q)\sim q^{-1/2}e^{-q/\sqrt{\lambda}}$ at large $q$. We show that the formal small-$q$ moment expansion has zero radius of convergence, that the small-dipole Mellin poles cancel against the Hankel kernel, and that the large-$q$ tail is controlled instead by the nearest complex branch points of the dilogarithm. The large-$q$ tail is a mathematical property of the chosen ansatz, not a prediction of the full BK equation in the dilute region.
\end{abstract}


\section{Introduction}

At small $x$ the gluon density of a hadron keeps growing until nonlinear effects begin to tame it. In the Color Glass Condensate (CGC) picture this process is described by correlators of Wilson lines, whose rapidity evolution follows the Balitsky hierarchy; in the large-$N_c$ mean-field limit the hierarchy closes into the Balitsky--Kovchegov (BK) equation \cite{Iancu:2002xk,Balitsky:1995ub,Kovchegov:1999yj}. The evolution generates a saturation scale $Q_s(Y)$ that separates a dense region, where multiple scattering matters, from a dilute region governed by linear BFKL evolution.

Gluon transverse-momentum-dependent distributions (TMDs) give a momentum-space view of this small-$x$ structure, with different gauge-link geometries leading to different distributions \cite{Mulders:2000sh,Dominguez:2011wm}. The color-dipole distribution studied here is the Fourier transform of a two-Wilson-line correlator, and it enters observables such as photon--jet correlations in the appropriate small-$x$ limits \cite{Dominguez:2011br,Marquet:2016cgx}.

An analytic dipole $S$-matrix is attractive because one expression can cover both the saturation boundary and the black-disc regime, and the Fourier transform can then be attempted without patching together several formulae. The dilogarithmic form of Ref.~\cite{Abir:2016fie} is of this kind. It reduces to an MV/GBW-like Gaussian \cite{McLerran:1994ni,Golec-Biernat:1998js} at small $r_\perp Q_s$ and to a Levin--Tuchin logarithmic Gaussian \cite{Levin:1999mw,Levin:2000mv} at large $r_\perp Q_s$. Reproducing familiar limits, however, does not tell us how far the approximation behind the expression can be trusted, nor whether its Fourier--Bessel transform has been computed correctly.

These are two separate questions. The first concerns the quadratic term of the BK equation and the range of dipole sizes over which dropping it is justified. The second concerns the transform itself: the interchange of an infinite series, an analytic continuation and an oscillatory integral. We take up both analytically. We establish where the linearisation in $S$ can be trusted, write the TMD as an exact Hankel transform in a single dimensionless variable, and work out its behaviour at small momentum, where the moment series turns out to diverge, and at large momentum, where the Mellin structure and the nearest branch points of the dilogarithm take over.

Our main results can be summarised as follows: For the ansatz, the TMD is an exact Hankel transform $G(q)$ of the single variable $q=k_\perp/Q_s$. At small $q$ it behaves as $M_0q^2$, although the associated moment expansion has zero radius of convergence. At large $q$ the poles of the Mellin transform cancel against the Hankel kernel, and the tail is instead set by the nearest branch points of the dilogarithm, which gives $G(q)\sim q^{-1/2}e^{-q/\sqrt{\lambda}}$. The large-$q$ tail is a property of the ansatz and not a dilute-region prediction of the BK equation.

The paper is organised as follows. Section~\ref{sec:ansatz} recalls the ansatz and asks how far the linearisation behind it can be trusted. Section~\ref{sec:analytic} is the analytic core of the paper: it derives the exact dimensionless Hankel transform (Sec.~\ref{sec:hankel}), analyses its small-momentum behaviour and the large-order growth of the radial moments (Sec.~\ref{sec:small}), proves the cancellation of the small-$u$ Mellin poles and diagnoses the failure of the inverse-power Bell-polynomial expansion (Sec.~\ref{sec:mellin}), and derives the large-momentum asymptotics from the complex branch points of the dilogarithm (Sec.~\ref{sec:branch}). Section~\ref{sec:disc} discusses geometric scaling and the missing perturbative logarithm and gives our conclusions.

\section{Dipole \texorpdfstring{$S$}{S}-matrix and domain of validity of the linearisation}
\label{sec:ansatz}

For a translationally invariant target the dipole $S$-matrix is
\begin{equation}
S_{01}(Y)=\frac{1}{N_c}
\left\langle
\operatorname{Tr}
U(\mathbf{x}_0,Y)U^\dagger(\mathbf{x}_1,Y)
\right\rangle,
\qquad
\mathbf{x}_{01}=\mathbf{x}_0-\mathbf{x}_1,
\label{eq:S01}
\end{equation}
and at leading order its rapidity evolution is given by the BK equation,
\begin{equation}
\frac{\partial S_{01}}{\partial Y}
=
\frac{\bar{\alpha}_s}{2\pi}
\int d^2\mathbf{x}_2\,
\frac{x_{01}^2}{x_{02}^2x_{21}^2}
\left[S_{02}S_{21}-S_{01}\right],
\qquad
\bar{\alpha}_s=\frac{\alpha_s N_c}{\pi}.
\label{eq:BK}
\end{equation}

Deep inside the black-disc region $S\ll1$. If the daughter dipoles also sit in this regime, then
\begin{equation}
S_{02}S_{21}\sim S^2\ll S\sim S_{01},
\label{eq:hier}
\end{equation}
and the nonlinear term in Eq.~\eqref{eq:BK} can be dropped, leaving
\begin{equation}
\frac{\partial S_{01}}{\partial Y}
\simeq
-\frac{\bar{\alpha}_s}{2\pi}\,S_{01}
\int d^2\mathbf{x}_2\,
\frac{x_{01}^2}{x_{02}^2x_{21}^2}.
\label{eq:lin}
\end{equation}
This is a linearisation in $S$, and it should not be confused with the BFKL linearisation in $N=1-S$, which holds on the other side of the saturation boundary. There parent and daughter dipoles are all dilute,
\begin{equation}
N\ll1,\qquad S=1-N\simeq1,\qquad S_{02}S_{21}=O(1),
\label{eq:dilute}
\end{equation}
and the product term is not small at all. Equations~\eqref{eq:hier} and \eqref{eq:dilute} show that the two linearisations live on opposite sides of the boundary.

With the transverse-size-dependent cutoff of Ref.~\cite{Abir:2016fie}, Eq.~\eqref{eq:lin} leads to
\begin{equation}
S(r_\perp,Y)=S_0
\exp\left[
\tau\,\operatorname{Li}_2
\left(-\lambda r_\perp^2 Q_s^2(Y)\right)
\right],
\qquad
\tau=\frac{1}{4.88},
\quad
\lambda=7.22.
\label{eq:ansatz}
\end{equation}
We keep $S_0$ explicit because constant factors move around when the dilogarithm reflection identity is used.

With $z=\lambda r_\perp^2Q_s^2(Y)$, the expansion $\operatorname{Li}_2(-z)=-z+z^2/4-\cdots$ at small $z$ gives
\begin{equation}
S(r_\perp,Y)=S_0\exp\left[
-\tau\lambda r_\perp^2 Q_s^2
+\frac{\tau\lambda^2}{4}r_\perp^4 Q_s^4
+\cdots
\right].
\label{eq:Ssmall}
\end{equation}
At leading order this is a Gaussian, much like the MV and GBW models. The likeness is algebraic, though: nothing here comes from solving the full BK equation in the dilute region. For $z\gg1$, $\operatorname{Li}_2(-z)=-\tfrac12\ln^2z-\pi^2/6+O(z^{-1})$, and the $S$-matrix becomes
\begin{equation}
S(r_\perp,Y)\simeq
S_0 e^{-\tau\pi^2/6}
\exp\left[
-\frac{\tau}{2}
\ln^2\left(\lambda r_\perp^2 Q_s^2\right)
\right]
\left[
1+O\left((r_\perp^2 Q_s^2)^{-1}\right)
\right],
\label{eq:Slarge}
\end{equation}
which is the characteristic Levin--Tuchin form \cite{Levin:1999mw,Levin:2000mv}. This one lies in the deep-saturation region, where dropping the quadratic term is justified parametrically.

The distinction matters in momentum space. Large $k_\perp$ probes small dipoles, $r_\perp\sim1/k_\perp$, which is exactly where the deep-saturation argument no longer supports the linearisation. Pushing Eq.~\eqref{eq:ansatz} into that region therefore tells us about the ansatz, not about the full BK equation.

\section{Analytic structure of the transform}
\label{sec:analytic}

\subsection{Hankel representation}
\label{sec:hankel}

The color-dipole gluon distribution is defined by
\begin{equation}
xF^{(1)}(x,k_\perp)
=
\frac{S_\perp N_c}{2\pi^2\alpha_s}
k_\perp^2
\int \frac{d^2r_\perp}{(2\pi)^2}
e^{-i\mathbf{k}_\perp\cdot\mathbf{r}_\perp}
S(r_\perp,Y).
\label{eq:def}
\end{equation}
Write the ansatz in terms of the scaling variable $u=r_\perp Q_s(Y)$ as
\begin{equation}
S(r_\perp,Y)=S_0\,s(u),\qquad
s(u)=\exp\left[\tau\operatorname{Li}_2(-\lambda u^2)\right].
\label{eq:s}
\end{equation}
For an azimuthally symmetric target the angular integral gives
\begin{equation*}
\int_0^{2\pi}d\phi\,e^{-ik_\perp r_\perp\cos\phi}=2\pi J_0(k_\perp r_\perp),
\end{equation*}
and with $q=k_\perp/Q_s(Y)$ the distribution takes the factorised form
\begin{equation}
xF^{(1)}(x,k_\perp)
=
\frac{S_\perp N_c S_0}{4\pi^3\alpha_s}
G(q),
\qquad
G(q)
=
q^2\int_0^\infty du\,uJ_0(qu)
\exp\left[
\tau\operatorname{Li}_2(-\lambda u^2)
\right].
\label{eq:G}
\end{equation}
This is an exact Hankel-transform representation for the chosen ansatz. It separates the dimensional normalisation from the dependence on momentum, so the rest of the analysis can be written in terms of $G(q)$ alone.

A first consequence is immediate. The ansatz depends on $Y$ and $r_\perp$ only through $u=r_\perp Q_s(Y)$, so its transform depends on momentum only through $q=k_\perp/Q_s(Y)$: geometric scaling is exact here. This follows from the one-scale form we assumed and does not show that the full BK or running-coupling BK solution scales exactly at arbitrarily large $q$; we return to this in Sec.~\ref{sec:disc}.

\subsection{Small-momentum behaviour and large-order growth\texorpdfstring{\\}{ }of the radial moments}
\label{sec:small}

Dividing Eq.~\eqref{eq:G} by $q^2$ leaves $\int_0^\infty du\,u\,J_0(qu)\,s(u)$. Since $|J_0(qu)|\le1$ and, by Eq.~\eqref{eq:Slarge}, $u\,s(u)\sim u\exp[-\tfrac{\tau}{2}\ln^2(\lambda u^2)]$ decays faster than any power, the integral converges absolutely and every radial moment is finite. Dominated convergence, with $J_0(qu)\to1$ pointwise, then gives
\begin{equation}
G(q)=M_0\,q^2+o(q^2),
\qquad
M_0=
\int_0^\infty du\,u
\exp\left[
\tau\operatorname{Li}_2(-\lambda u^2)
\right],
\label{eq:Gsmall}
\end{equation}
with no assumption about a convergent Taylor series.

One can ask whether the kernel can nevertheless be expanded to get more. Substituting $J_0(qu)=\sum_{n=0}^\infty\frac{(-1)^n}{(n!)^2}(qu/2)^{2n}$ formally gives
\begin{equation}
G(q)\sim
q^2\sum_{n=0}^{\infty}
\frac{(-1)^n q^{2n}}{4^n(n!)^2}M_n,
\qquad
M_n=
\int_0^\infty du\,u^{2n+1}
\exp\left[
\tau\operatorname{Li}_2(-\lambda u^2)
\right].
\label{eq:moments}
\end{equation}
At any fixed order the required moment is finite, but whether the infinite series converges depends on the large-$n$ behaviour of $M_n$. The factor $u^{2n+1}$ pushes the integral toward large $u$, where Eq.~\eqref{eq:Slarge} applies. A saddle-point evaluation in $t=\ln(\lambda u^2)$, with the saddle at $t_*=(n+1)/\tau\gg1$, which justifies the large-$u$ form, gives
\begin{equation}
M_n\sim
\frac{1}{2}e^{-\tau\pi^2/6}
\sqrt{\frac{2\pi}{\tau}}\,
\lambda^{-(n+1)}
\exp\left[
\frac{(n+1)^2}{2\tau}
\right].
\label{eq:Mnasym}
\end{equation}
For the coefficient $a_n=M_n/[4^n(n!)^2]$ of $q^{2n+2}$, Stirling's formula then gives $n^{-1}\ln|a_n|=n/(2\tau)-2\ln n+O(1)$, which diverges linearly, so $\lim_{n\to\infty}|a_n|^{1/n}=\infty$. The power series in $q^2$ therefore has zero radius of convergence even though every moment and every finite derivative at the origin exists. In Eq.~\eqref{eq:moments}, the symbol $\sim$ denotes a fixed-order asymptotic expansion at $q=0$; it is of no practical use once $q$ is of order unity.

\subsection{Mellin analysis, pole cancellation and failure of the inverse-power expansion}
\label{sec:mellin}

The zero radius of convergence explains why local moments cannot give a global representation. To find out what governs the opposite end of the spectrum we turn to the Mellin transform, and ask whether the analytic small-$u$ powers can generate a finite-$q$ tail through residues. We define
\begin{equation}
\widetilde{S}(s)
=
\int_0^\infty du\,u^{s-1}
\exp\left[
\tau\operatorname{Li}_2(-\lambda u^2)
\right].
\label{eq:Mellin}
\end{equation}
The log-Gaussian decay at large $u$ puts no upper bound on $\operatorname{Re}s$, and since the integrand tends to unity at the origin the integral converges initially for $\operatorname{Re}s>0$. Splitting it at a point $0<\rho<1/\sqrt\lambda$, the part above $\rho$ is entire in $s$, while the small-$u$ series $s(u)=\sum_{m}c_mu^{2m}$, with $c_0=1$, $c_1=-\tau\lambda$, $c_2=\lambda^2(\tau/4+\tau^2/2)$, integrates term by term below $\rho$. Hence $\widetilde S(s)$ is meromorphic, with simple poles at $s=-2m$ ($m=0,1,2,\ldots$) and residues $c_m$.

Taking the Mellin transform of Eq.~\eqref{eq:G} and using the order-zero Bessel Mellin formula $\int_0^\infty dq\,q^{s+1}J_0(qu)=u^{-s-2}2^{s+1}\Gamma(1+s/2)/\Gamma(-s/2)$ \cite{DLMF10}, we obtain
\begin{equation}
\int_0^\infty dq\,q^{s-1}G(q)
=
2^{s+1}
\frac{\Gamma(1+s/2)}{\Gamma(-s/2)}
\widetilde{S}(-s).
\label{eq:MellinG}
\end{equation}
The Bessel integral converges only conditionally at infinity, so the order of integration is exchanged with an Abel regulator $e^{-\epsilon q}$ and the limit $\epsilon\to0^+$ is taken by analytic continuation, which avoids an unqualified appeal to Fubini's theorem. The small-$q$ behaviour $G=O(q^2)$ requires $\operatorname{Re}s>-2$ and the Bessel formula holds directly for $\operatorname{Re}s<-1/2$, so Eq.~\eqref{eq:MellinG} is valid first in the common strip $-2<\operatorname{Re}s<-\tfrac12$ and then across the complex $s$-plane by analytic continuation.

The coordinate-space poles now cancel. At $s=2m$, $\widetilde S(-s)$ has a simple pole with residue $-c_m$, while $1/\Gamma(-s/2)$ has a simple zero, so the product in Eq.~\eqref{eq:MellinG} is finite. None of the analytic small-$u$ powers produces a Mellin pole of $G$ at $s=0,2,4,\ldots$; equivalently, polynomial terms in coordinate space transform into distributions supported at $q=0$ and cannot generate an algebraic tail at $q>0$. This is the key negative result of the Mellin analysis: the large-$q$ behaviour cannot come from an ordinary inverse-power expansion.

It also shows why a natural route to a closed-form TMD, based on the dilogarithm reflection identity and complete Bell polynomials, fails to reproduce the transform. The reflection identity writes the integrand as a log-Gaussian multiplied by $\exp[-\tau\operatorname{Li}_2(-z^{-1})]$ with $z=\lambda u^2$, and exponentiating the inverse-$z$ series of the last factor generates the Bell-polynomial series. That series converges only for $|z|>1$, whereas the Hankel integral runs over $0<u<\infty$, including $z<1$; it is not uniformly convergent there, each separate term becomes singular at $u=0$, and interchanging the infinite sum with the Hankel integral is unjustified without a further uniform-convergence argument. Furthermore, when integrating term by term with a Mellin regulator $\eta$, the finite part of the small-regulator expansion contains $\psi(j)$ and higher orders contain higher polygamma functions, which grow with the summation index $j$, so dropping them on the assumption that a momentum logarithm dominates is not uniform in $j$. Two nonuniform steps therefore occur: the inverse-$z$ expansion is used outside its domain before integration, and the regulator expansion is truncated before the infinite $j$ sum is under control. The exact Mellin cancellation shows that such a procedure cannot reproduce the finite-$q$ transform.

\subsection{Branch-point contribution to the large-\texorpdfstring{$q$}{q} tail}
\label{sec:branch}

Because the Mellin cancellation rules out an algebraic tail from the analytic small-$u$ series, what remains at large $q$ must come from singularities that the small-$u$ Taylor series cannot see, namely the nearest complex branch points of the dilogarithm. Since $\operatorname{Li}_2(z)$ has its principal branch cut starting at $z=1$ \cite{DLMF25}, $\operatorname{Li}_2(-\lambda u^2)$ branches at
\begin{equation}
u=\pm ia,
\qquad
a=\frac{1}{\sqrt{\lambda}},
\label{eq:bp}
\end{equation}
with the cuts running from $ia$ upward and from $-ia$ downward along the imaginary axis.

For $q>0$ we decompose $J_0(qu)=\tfrac12\left[H_0^{(1)}(qu)+H_0^{(2)}(qu)\right]$. The Hankel function $H_0^{(1)}$ is exponentially damped for $\operatorname{Im}u>0$ and $H_0^{(2)}$ for $\operatorname{Im}u<0$, so the contour for $H_0^{(1)}$ can be deformed into the upper half-plane and that for $H_0^{(2)}$ into the lower half-plane. The outer arcs vanish because both the Hankel exponential and the log-Gaussian behaviour of $s(u)$ suppress the integrand. The first obstacles met by the deformed contours are the two cuts starting at $u=\pm ia$, and the discontinuities across them fix the leading exponentially small contribution at large momentum \cite{Olver}. This is an exact statement about the transform of the ansatz, not about the physical validity of the ansatz itself.

Near a branch point let $\delta=1+\lambda u^2=\lambda(u^2+a^2)$. The dilogarithm then behaves as $\operatorname{Li}_2(1-\delta)=\pi^2/6+\delta\ln\delta-\delta+O(\delta^2\ln\delta)$, so that
\begin{equation}
s(u)
=
S_b\left[
1+\tau\delta\ln\delta-\tau\delta+O(\delta^2\ln^2\delta)
\right],
\qquad
S_b=e^{\tau\pi^2/6}.
\label{eq:Sb}
\end{equation}
Terms analytic in $\delta$ have no discontinuity across the cut and, extended as polynomials, transform into distributions supported at $q=0$. Only $\delta\ln\delta$ carries the leading discontinuity; constants inside the logarithm add analytic multiples of $u^2+a^2$ and leave the discontinuity unchanged. The noncontact finite-$q$ tail is therefore generated by $\lambda(u^2+a^2)\ln(u^2+a^2)$. Its transform follows from the order-zero Hankel transform of $(u^2+a^2)^{-1}$ \cite{DLMF10},
\begin{equation}
\int_0^\infty du\,uJ_0(qu)
\ln(u^2+a^2)
=
-\frac{2a}{q}K_1(aq),\qquad q>0,
\label{eq:ln}
\end{equation}
up to an $a$-independent contact term at $q=0$, together with the fact that multiplication by $u^2$ acts on the order-zero Hankel transform as the negative Bessel operator $-(d^2/dq^2+q^{-1}d/dq)$. Carrying this out and multiplying by $\tau S_b$ gives the leading branch-point approximation for $q>0$:
\begin{equation}
G_{\mathrm{br}}(q)
=
4\tau S_b
\left[
K_0(x)+\frac{2K_1(x)}{x}
\right],
\qquad
x=\frac{q}{\sqrt{\lambda}}.
\label{eq:Gbr}
\end{equation}
Higher powers of $\delta$ in Eq.~\eqref{eq:Sb} produce subleading corrections at large $x$. Since $K_\nu(x)\sim\sqrt{\pi/(2x)}\,e^{-x}$ at large $x$, the $K_0(x)$ term supplies the leading power while $2K_1(x)/x$ enters one power of $x$ higher, which fixes both the exponential decay scale and the overall prefactor of the large-$q$ tail:
\begin{equation}
G(q)
\sim
C_\infty q^{-1/2}
e^{-q/\sqrt{\lambda}},
\qquad
C_\infty
=
2\tau\sqrt{2\pi}\,
\lambda^{1/4}e^{\tau\pi^2/6}.
\label{eq:Ginf}
\end{equation}

\section{Discussion and conclusions}
\label{sec:disc}

The validity of the mathematical transform and the validity of the underlying physical approximation are separate matters, and it is worth being explicit about what our results imply physically.

The transform scales geometrically because the $S$-matrix \eqref{eq:ansatz} depends on $r_\perp$ and $Y$ only through $u=r_\perp Q_s(Y)$. A change of $Q_s$ then shifts the curve when it is plotted against the dimensional $k_\perp$ while leaving $G(k_\perp/Q_s)$ untouched, so curves drawn for different $Q_s$ can cross purely because of this kinematic rescaling. Such crossings should not be taken as model-independent dynamical signals without full evolution and the extra factors that enter physical observables.

Fixed-coupling BK evolution can produce an extended geometric-scaling window above $Q_s$, but exact scaling is not expected to survive at arbitrarily large momentum once running coupling, the initial condition and collinear evolution come into play. Our ansatz assumes a single scaling variable from the start, so it cannot say how large these violations are or what they look like.

The same caution applies to the large-$q$ tail, which should not be identified with the perturbative QCD tail without further argument. The small-$u$ expansion \eqref{eq:Ssmall} is analytic in $u^2$ and lacks the Coulomb logarithm of the perturbative small-dipole amplitude in the McLerran--Venugopalan (MV) model \cite{McLerran:1994ni},
\begin{equation}
1-S(u)\sim
u^2\ln\left(\frac{1}{u^2\Lambda^2}\right).
\label{eq:coulomb}
\end{equation}
It is this logarithm that produces the familiar power-law behaviour after Fourier transformation, so the ansatz does not capture the correct perturbative small-dipole structure. A reliable prediction over the whole momentum range requires either a solution of the full BK or running-coupling BK equation followed by the appropriate transform, or a carefully matched coordinate-space amplitude with the right dilute-region behaviour, including the relevant anomalous dimension and logarithms.

To summarise, the dilogarithmic $S$-matrix of Ref.~\cite{Abir:2016fie} comes from the BK equation linearised in $S$, a step that is justified in the deep-saturation region, $S\ll1$, but not in the far-dilute region, $S\simeq1$. Its MV/GBW-like small-dipole behaviour should therefore be seen as an interpolation. For the ansatz itself, the exact Hankel representation \eqref{eq:G} is the right starting point, and its two endpoints are
\begin{equation}
G(q)=M_0q^2+o(q^2)\quad(q\to0),
\qquad
G(q)\sim 2\tau\sqrt{2\pi}\,\lambda^{1/4}e^{\tau\pi^2/6}\,q^{-1/2}e^{-q/\sqrt{\lambda}}\quad(q\to\infty).
\label{eq:endpoints}
\end{equation}
The first follows from dominated convergence, although the associated moment series has zero radius of convergence due to the log-normal saddle-point growth of the higher moments. The second is controlled by the nearest complex branch points of the dilogarithm and lies beyond all orders in inverse powers of $q$. The poles generated by the analytic small-$u$ expansion are cancelled by zeros of the Hankel kernel and cannot account for the finite-$q$ tail.

\nocite{Siddiqah:2018}

\bibliographystyle{QCDEX2026}
\bibliography{QCDEX2026}

\end{document}